%% file: Qubo_nmc_dwave.tex
\documentclass[conference,final]{IEEEtran}
\IEEEoverridecommandlockouts
\usepackage{cite}
\usepackage{amsmath,amssymb,amsfonts}
\usepackage{algorithmic}
\usepackage{graphicx}
\usepackage{textcomp}
\usepackage{booktabs}

\usepackage{array}
\usepackage{xcolor}
\usepackage{siunitx}
\usepackage[linesnumbered,ruled,vlined]{algorithm2e}

\begin{document}
\title{Benchmarking of QUBO Solvers Across Heterogeneous Computing Substrates: Event-based, Classical, and Quantum}
\author{

\IEEEauthorblockN{Krishna Kant Singh\textsuperscript{*}}
\IEEEauthorblockA{
\textit{Simulation \& Data Lab Neuroscience} \\
\textit{Jülich Supercomputing Centre}\\
\textit{Forschungszentrum Jülich}\\
Jülich, Germany\\
ORCID: 0000-0002-7472-6299}
\and
\IEEEauthorblockN{Jannik Luboeinski\textsuperscript{*}}
\IEEEauthorblockA{
\textit{Simulation \& Data Lab Neuroscience} \\
\textit{Jülich Supercomputing Centre}\\
\textit{Forschungszentrum Jülich}\\
Jülich, Germany\\
ORCID:  0000-0002-1959-5644}
\and
\IEEEauthorblockN{Ashwin Kumar Karnad}
\IEEEauthorblockA{
\textit{Quantum Information Processing}\\
\textit{Jülich Supercomputing Centre}\\
\textit{Forschungszentrum Jülich}\\
Jülich, Germany\\
ORCID: 0000-0001-8162-1957}
\and
\IEEEauthorblockN{Carlos D. Gonzalez Calaza}
\IEEEauthorblockA{
\textit{Quantum Information Processing}\\
\textit{Jülich Supercomputing Centre}\\
\textit{Forschungszentrum Jülich}\\
\textit{RWTH Aachen University}\\
Jülich / Aachen, Germany\\
ORCID: 0000-0001-8467-8633}
\and
\IEEEauthorblockN{Kristel Michielsen}
\IEEEauthorblockA{
\textit{Quantum Information Processing}\\
\textit{Jülich Supercomputing Centre}\\
\textit{Forschungszentrum Jülich}\\
\textit{AIDAS, Jülich}\\
\textit{Universität zu Köln}\\
Jülich / Cologne, Germany\\
ORCID: 0000-0003-1444-4262}
%{\footnotesize \textsuperscript{*}co-first authorship}

\and
\IEEEauthorblockN{Guido Trensch}
\IEEEauthorblockA{
\textit{Simulation \& Data Lab Neuroscience} \\
\textit{Jülich Supercomputing Centre}\\
\textit{Forschungszentrum Jülich}\\
Jülich, Germany\\
ORCID: 0000-0003-0411-3726}

\and
\IEEEauthorblockN{Sandra Diaz-Pier}
\IEEEauthorblockA{
\textit{Simulation \& Data Lab Neuroscience} \\
\textit{Jülich Supercomputing Centre}\\
\textit{Forschungszentrum Jülich}\\
Jülich, Germany\\
ORCID: 0000-0002-3168-5394}

\thanks{*These authors contributed equally.

\noindent This research was supported by the Helmholtz Joint Lab ``Supercomputing and Modeling for the Human Brain''. The authors gratefully acknowledge funding through the ``EC Horizon Europe Framework Programme'' under grant agreement 101147319 (EBRAINS 2.0), and ``EFRE/JTF-Programm NRW 2021–2027'' program for the project ``ESAB: Event-Based Supercomputer for AI and Beyond'' (grant number EFRE-20500103). The authors further gratefully acknowledge the Jülich Supercomputing Centre for funding this project by providing computing time on D-Wave quantum annealing systems (including the Advantage2™ System JUPSI) through the J\"ulich UNified Infrastructure for Quantum computing (JUNIQ), and the Gesellschaft für wissenschaftliche Datenverarbeitung mbH Göttingen (GWDG) for access to SpiNNaker2 resources provided via the AI service center KISSKI.}
}

\maketitle

\input{sections/abstract} 
% include -> issue a clear page :(


% =======================================
% \section{Introduction}
\input{sections/introduction/introductionQuboMotivation}

% =======================================
%\section{Background}
%\label{sec:background}
%\input{sections/background/qubo2NMC}
% =======================================
\section{Methods}

\subsection{MaxCut formulated as QUBO (or Ising) problem}
\label{sec:maxcut_qubo}
\input{sections/Methods/maxcut_qubo}

% \begin{figure}
%     \centering
%     \includegraphics[width=0.8\linewidth]{Figures/msa.png}
%     \caption{Placeholder}
%     \label{fig:enter-label}
% \end{figure}
%\subsection{Solvers}

%\subsection{Solving QUBO via sampling from stochastic neural dynamics} 
\subsection{Solving QUBO via stochastic neural sampling} 
\label{sec:snl_solver}
\input{sections/Methods/snl_solver}

\subsection{Implementation on HPC hardware using the NEST simulator}
\label{sec:nest_implementation}
\input{sections/Methods/impl_snl_nest}

\subsection{Implementation on SpiNNaker2}
\label{sec:s2_implementation}
\input{sections/Methods/impl_snl_s2}

\subsection{Implementation on D-Wave Advantage quantum annealer}
\label{sec:dwave_implementation}
\input{sections/Methods/dwave}

\subsection{Multi-paradigm multi-site workflow}
\input{sections/Methods/workflow}

\subsection{Benchmark suite}
\label{sec:datasets}
\input{sections/datasets}

% =======================================
\section{Results}
% \label{sec:results}

\input{sections/Results/results}
\section{Discussion}
\label{sec:discussion}
%\input{sections/discussion/discussion_old}
\input{sections/discussion/discussion}

% =======================================
%\section*{Acknowledgments}
% now in \thanks{}

% =======================================
\section*{Author contributions}

Conceptualization: KKS and JL, with initial contribution from AKK. Implementation and experiments on NEST/HPC and SpiNNaker2: KKS and JL. Experiments on D-Wave: AKK, with support from CDGC. Funding and resources: KM, GT, SDP. Writing of original draft: KKS and JL. All authors reviewed and edited the manuscript.

% =======================================
\bibliographystyle{IEEEtran}
\bibliography{references}

%vspace{12pt}
%\color{red}
%IEEE conference templates contain guidance text for composing and formatting conference papers. Please ensure that all template text is removed from your conference paper prior to submission to the conference. Failure to remove the template text from your paper may result in your paper not being published.

\end{document}

%% file: sections/abstract.tex
\begin{abstract}
Quadratic Unconstrained Binary Optimization (QUBO) can be used to describe a wide range of optimization problems. Quantum annealers are suitable for solving QUBO-formulated problems, however, recent studies have demonstrated that neuromorphic hardware and spiking neural networks (SNNs) have a strong potential for solving QUBO problems as well. Nevertheless, direct and systematic comparison of QUBO solvers across conventional high-performance computing (HPC), neuromorphic computing, and quantum computing paradigms remains an open challenge.

In this work, we present a framework that enables to investigate the performance of QUBO solvers across such computing substrates. As an example, we consider the quality of solution for the maximum cut problem across an SNN-based solver running on a conventional HPC cluster using the NEST simulator, a similar solver running on the event-based SpiNNaker2 platform, and quantum annealing on D-Wave Advantage and Advantage2 systems.

Our framework consists of six selected datasets that enable to consistently compare the different computing substrates across different graph types of varied size and density. Furthermore, it comprises a multi-site execution workflow that connects to the hardware-specific platform interfaces, using an Apptainer-based software environment for consistent experiment execution.

In first results on the selected solvers and hardware platforms, we observe that for large dense graphs, SNN-based solvers may be better suited, while quantum annealers can yield better solutions on smaller sparse graphs. However, for very large dense graphs, the need to use the restricted SRAM resources of the SpiNNaker2 hardware still imposes a limit.

In summary, this study provides a common benchmarking methodology for evaluating QUBO solvers across different computing systems. Thereby, it enables to identify and investigate trade-offs between different performance parameters (including the quality of solution).
\end{abstract}

%% file: sections/introduction/introductionQuboMotivation.tex
\section{Introduction}

Many problems in scheduling, routing, machine learning, and statistical inference can be formulated as quadratic unconstrained binary optimisation (QUBO) problems, or equivalently as the search for the ground state of an Ising model~\cite{lucas2014ising}. This constitutes a common interface for optimisation approaches that rely on very different computing principles and substrates, including classical simulated annealing~\cite{kirkpatrick1983optimization}, quantum annealers~\cite{johnson2011quantum}, and spiking neuromorphic systems~\cite{mohseni2022ising,davies2021loihi,chen2025neurosa}. To test the performance of these approaches and identify possible differences, they need to be evaluated on identical problem instances.

Quantum annealers natively encode QUBO problems as Ising spin Hamiltonians \cite{johnson2011quantum,lucas2014ising}. However, state-of-the-art devices are not yet able to address large-scale or densely connected problems effectively \cite{albash2018adiabatic}, mainly due to limited qubit counts, sparse hardware connectivity requiring minor embedding, and physical noise.
Spiking neural networks (SNNs) provide another natural substrate for QUBO optimisation: binary variables can be represented by neuronal spiking states and interactions by synaptic weights, while stochastic input drives the search for low-energy configurations. Previous approaches include solvers based on stochastic leaky integrate-and-fire (LIF) circuits~\cite{theilman2022lif}, spiking coherent Ising machines~\cite{lu2023snncim}, and neuromorphic simulated annealing~\cite{chen2025neurosa}. However, the behaviour of such solvers relies on the concrete implementation of the underlying neuronal dynamics, which is subject to hardware constraints. In particular, transferring a solver from conventional von Neumann architecture to neuromorphic hardware can introduce differences in numerical precision as well as in stochastic properties that potentially affect the quality of the solution \cite{pierro2024solving,chen2025neurosa}. Thus, a systematic evaluation of SNN solvers for QUBO problems requires reference implementations as well as common problem instances.

The existing NeuroBench framework~\cite{yik2025neurobench}, neuromorphic studies on the solution of %Maximum-Cut (MaxCut) and Maximum Independent Set 
QUBO problems~\cite{theilman2022lif,chen2025neurosa,pierro2024solving}, and quantum--classical comparisons~\cite{vodeb2024maxcut} address different paradigms and oftentimes use different instances and evaluation procedures. A comparative evaluation of SNN solvers for QUBO problems, considering their implementation on conventional and neuromorphic hardware as well as a comparison with quantum annealing and classical optimisation, therefore remains challenging.

In this work, we present a benchmarking approach that enables such a comparative evaluation. Our approach includes:
\begin{enumerate}
\item a benchmarking suite which combines new and existing datasets, comprising in total 2{,}202 instances, covering sparsely and densely connected Erd\H{o}s--R\'enyi graphs (with known exact solutions for smaller graphs), %($n=8$--$256$, with exact optima for $n\leq24$), 
fully connected graphs established in quantum computing benchmarking~\cite{juniq_wmc,karnad2026jbs,montanezbarrera2025lrqaoa}, a set of real-world graphs~\cite{rossi2015networkrepository,theilman2022lif}, and the established G-set dataset~\cite{helmberg2000gset};

\item a multi-site execution workflow that connects to the hardware-specific platform interfaces and uses a common Apptainer-based software environment to support consistent experiment execution across the different production-grade computing platforms \cite{singh2026containers,singh2026unifying}.
\end{enumerate}

To showcase our approach, we consider the Maximum-Cut (MaxCut) problem~\cite{karp1972reducibility}, which is an NP-hard optimisation problem that maps directly to QUBO without penalty terms. For solving this with neural sampling, we consider a simple SNN-based algorithm built on a network of stochastic leaky integrate-and-fire (LIF) neurons, which we therefore call the Simple Noisy LIF (SNL) solver. We implement this solver in the NEST simulator~\cite{nest3_10} for execution on conventional high-performance computing (HPC) systems, and develop a corresponding implementation on the SpiNNaker2 platform \cite{scholze2026spinnaker2}. Both implementations follow the same mathematical basis, mapping QUBO coefficients to neuronal input currents and synaptic weights, while accommodating platform-specific numerical precision and noise. %The SpiNNaker-2 implementation uses LIF neurons with Ornstein--Uhlenbeck (OU) noise. 

Based on this, we perform a cross-platform evaluation of the solution quality obtained from the NEST and SpiNNaker2 SNN implementations, D-Wave Advantage and Advantage2 quantum annealers, classical simulated annealing, and classical greedy search. By our systematic benchmarking approach and evaluation, we provide a basis for assessing how the performance of QUBO solvers may vary across different production-grade and commercially available computing substrates, including SpiNNaker2, D-Wave Advantage/Advantage2, and classical HPC hardware, and identify strengths and weaknesses of the individual substrates.

% Contributions:
%\begin{enumerate}
%\item A MaxCut benchmark suite of 1{,}422 instances, covering generated Erd\H{o}s--R\'enyi graphs ($n=8$--$256$, with exact optima for $n\leq24$), fully connected weighted instances~\cite{juniq_wmc,montanezbarrera2025lrqaoa}, real-world graphs~\cite{rossi2015networkrepository,theilman2022lif}, and the G-set~\cite{helmberg2000gset}.
%
%\item A multi-site execution workflow that uses existing platform interfaces and a common Apptainer-based software environment to support consistent experiment execution.
%
%\item A stochastic LIF-based QUBO solver implemented in NEST for HPC systems and ported to SpiNNaker-2 using corresponding hardware-supported neuronal dynamics.
%
%\item A cross-platform evaluation of solution quality, comparing the NEST and SpiNNaker-2 implementations with D-Wave Advantage quantum annealers, simulated annealing, and greedy local search on common instances.
%\end{enumerate}

%% file: sections/Methods/maxcut_qubo.tex
For a graph $G=(V,E)$ with edge weights $w_{ij}$, the goal of MaxCut is to partition the vertices $V$ into two sets, maximising the total weight of the edges $E_\text{cut} \subseteq E$ connecting them. Let $x_i\in\{0,1\}$ indicate the set to which vertex $i$ belongs. The problem can then be formulated as a Quadratic Unconstrained Binary Optimisation (QUBO) problem \cite{glover2019quantum}, where the objective is to find the binary vector $\mathbf{x}\in\{0,1\}^N$ that minimises the energy
\begin{equation}
E^{*}(\mathbf{x}) = \mathbf{x}^{\top}Q\,\mathbf{x}
= \sum_{i=1}^{N} Q_{ii}x_i + \sum_{i<j} Q_{ij}x_ix_j,
\label{eq:qubo_energy}
\end{equation}
with $Q_{ii}=-d_i$ and $Q_{ij}=2w_{ij}$ for $i<j$, where
$d_i=\sum_j w_{ij}$ is the weighted degree of vertex $i$ and $Q$ is
upper triangular. This is equivalent to the formulation as an Ising problem~\cite{lucas2014ising,mohseni2022ising}.

%% file: sections/Methods/snl_solver.tex
As previous studies have demonstrated \cite{theilman2022lif,pierro2024solving,chen2025neurosa}, QUBO formulations can be solved by exploiting spiking neural dynamics. Such spike-based solvers, including the SNL solver that we consider here, draw from the neural sampling
framework~\cite{buesing2011neural}. This posits that networks of stochastic spiking neurons can efficiently sample from probability distributions over binary states, where a neuron's state is defined by its refractory period following a spike.

Our SNL solver consists of a recurrent network of stochastic LIF neurons with current-based exponential synapses. The neuronal activity approximately samples the
Boltzmann distribution $p(\mathbf{x})\propto\exp[-\beta E^{*}(\mathbf{x})]$ within the calibrated regime of weak couplings,
with energy $E^{*}$ (Eq.~\ref{eq:qubo_energy}) and inverse temperature
$\beta$~\cite{buesing2011neural,petrovici2016stochastic,neftci2014event}.
For the MaxCut QUBO formulation, each neuron corresponds to exactly one graph vertex, and non-zero QUBO interactions are represented by synaptic connections between the respective neurons.

Stochasticity is introduced through independent excitatory and inhibitory Poisson spike trains of equal rate and opposite weight~(cf.~\cite{petrovici2016stochastic}). This balanced input provides fluctuations that enable neurons to transition between active and inactive states. Following neural sampling~\cite{buesing2011neural}, neuron $i$ is considered active ($x_i=1$) during the refractory period  $t_{\mathrm{ref}}$ after each spike. Its activation is then approximately logistic in the input
current, yielding the following mapping for the bias current $I_{e,i}$ and the synaptic weight $J_{ij}$ \cite{neftci2014event, leng2018spiking}:
\begin{align}
  I_{e,i} &= I_0-\alpha\beta Q_{ii}, \label{eq:bias_map}\\
  J_{ij}  &= -\alpha\beta(Q_{ij}+Q_{ji}), \qquad i\neq j,
  \label{eq:weight_map}
\end{align}
with the offset and width parameters $I_0$ and $\alpha$, respectively. We determine these parameters empirically from simulating uncoupled neurons with the same Poisson input as for the solver, and estimating the active-state probability. We perform this calibration once for the selected neuronal configuration.

To balance exploration and exploitation while searching for the best possible solution, we use an annealing schedule analogous to simulated annealing~\cite{kirkpatrick1983optimization}. For this, we increase the inverse temperature $\beta$ along a geometric schedule $\beta_{1}=0.1<\beta_{2}<\dots<\beta_{20}=20.0$. The network state evolves across the annealing schedule, with a short burn-in period at each new $\beta$ setting. The annealing strengthens with each step the neuronal biases and synaptic weights (Eqs.~\eqref{eq:bias_map} \& \eqref{eq:weight_map}) while the noise stays fixed. Thereby, lower-energy configurations become progressively favoured.

%% file: sections/Methods/impl_snl_nest.tex
To simulate LIF neurons with exponentially decaying postsynaptic currents, we used the \texttt{iaf\_psc\_exp} implementation provided by NEST. The membrane potential of a neuron $i$ described by this model follows the equation:
\begin{align}
    \frac{dV_{\text{m},i}(t)}{dt} = - \frac{V_\text{m}(t) - E_\text{L}}{\tau_\text{m}} + \frac{I_{\text{syn},i}(t) + I_{\text{e},i}}{C_\text{m}}.
\end{align}
where $\tau_\text{m}$ is a time constant, $I_{\text{e},i}$ denotes the neuron-specific constant input current (cf. Eq.~\ref{eq:bias_map}), $C_\text{m}$ is the membrane capacitance, and $E_\text{L}$ is the leak/equilibrium potential.

Every time $V_\text{m}$ crosses the threshold $V_\text{th}$, a spike is triggered and the membrane potential is reset to $V_\text{reset}$, where it is forced to stay for the duration of the refractory period $t_\text{refract}$. %The spiking activity of all $N$ neurons in the current timestep is given by the binary vector $s(t) \in \mathbb{R}^N$.
The occurring spikes elicit the following current in the postsynaptic neuron $i$:
\begin{align}
I_{\text{syn},i}(t) =
& \sum\limits_j\sum\limits_k w_{ij} \cdot
\exp \left(-\frac{t-t^k_j -t_\text{delay}}{\tau_\text{syn}}\right)\nonumber\\
& \cdot \Theta (t-t^k_j -t_\text{delay})
\end{align}
where $t^k_j$ are the spike times of the presynaptic neuron $j$, $t_\text{delay}$ is the synaptic delay, $\tau_\text{syn}$ is the synaptic time constant, and $\Theta(\cdot)$ is the Heaviside step function. In addition, each neuron receives the excitatory and inhibitory Poisson-distributed spike input with synaptic weight $\pm w_\text{noise}$.

The simulated annealing protocol is implemented such that the full annealing schedule is performed within one network simulation, without the overhead of multiple setup and retrieval phases.

The used parameter values are provided in Table~\ref{tab:params_snl}. We used the NEST release version 3.10.0 to run the simulations on the JUSUF HPC cluster at the Jülich Supercomputing Centre (JSC).

% \begin{table}[]
    % \small
    % \begin{center}
    % \begin{tabular}{|p{2.0cm}|p{2.0cm}|p{3.0cm}|}

\begin{table}[t]
\centering\footnotesize
\setlength{\tabcolsep}{1pt}
\caption{Parameters for the Simple Noisy LIF (SNL) solver implementation in NEST and on SpiNNaker2.} 
\begin{tabular}{@{}lrr@{}}
\toprule
     Symbol & Value & Description\\
	\hline
    $\Delta t$ & $0.1$\unit{ms} & Timestep\\
    $T$ & $0.5$\unit{s} & Total runtime\\
	\hline
    $\tau_\text{m}$ & $1.0$\unit{ms} & Membrane time constant\\
    % \hline
    $I_\text{0}$ & $148\unit{pA}$ & Constant current offset\\
    $\alpha$ & $65\unit{pA}$ & Current width\\
	% \hline
    $C_\text{m}$ & $10.0$\unit{pF} & Membrane capacitance \\
	% \hline
    $E_\text{L}$ & $-65.0$\unit{mV} & Leak/equilibrium potential \\
	% \hline
    $V_\text{th}$ & $-50.0$\unit{mV} & Spike threshold potential\\
	% \hline
    $V_\text{reset}$ & $-65.0$\unit{mV} & Reset potential following a spike\\
	% \hline
    $t_\text{refract}$ & $10.0$\unit{ms} & Refractory period \\
	% \hline
    $\tau_\text{syn}$ & $10.0$\unit{ms} & Synaptic time constant\\
    % \hline
    $t_\text{syn}$ & $0.1$\unit{ms} & Synaptic delay\\
    % \hline
    $w_\text{noise}$ & $5.0$\unit{pA} & Weight of the noise input\\
    % \hline
    \bottomrule
    \end{tabular}
    \label{tab:params_snl}
    % \end{center}
\end{table}

% \begin{table}[t]
% \centering\footnotesize
% \setlength{\tabcolsep}{1pt}
% \toprule
%      Symbol & Value & Description}\\
% 	\hline
% 	\hline
%     $\Delta t$ & $0.1$\unit{ms} & Timestep\\
% 	\hline
%     $\tau_\text{m}$ & $1.0$\unit{ms} & Membrane time constant\\
%     \hline
%     $I_\text{e}$ & $x$ & Constant input current\\
% 	\hline
%     $C_\text{m}$ & $10.0$\unit{pF} & Membrane capacitance \\
% 	\hline
%     $E_\text{L}$ & $-65.0$\unit{mV} & Leak/equilibrium potential \\
% 	\hline
%     $V_\text{th}$ & $-50.0$\unit{mV} & Threshold potential for triggering a spike\\
% 	\hline
%     $V_\text{reset}$ & $-65.0$\unit{mV} & Reset potential following a spike\\
% 	\hline
%     $t_\text{refract}$ & $10.0$\unit{ms} & Refractory period \\
% 	\hline
%     $\tau_\text{syn}$ & $10.0$\unit{ms} & Synaptic time constant\\
%     \hline
%     $t_\text{syn}$ & $0.1$\unit{ms} & Synaptic delay\\
%     \hline
%     $w_\text{noise}$ & $5.0$\unit{pA} & Weight of the noise input\\
%     \hline
%     \end{tabular}
%     \caption{%
%       {{Parameters for the Simple Noisy LIF (SNL) solver implementation in NEST and on SpiNNaker2.} 
%     \label{tab:params_snl}}}
%     \end{center}
% \end{table}

%% file: sections/Methods/impl_snl_s2.tex
SpiNNaker2 is a fully digital, massively parallel compute platform that features globally asynchronous communication for spiking neural networks and other event-based workloads. Each chip has 152 processing elements, including an ARM Cortex M4F compute core with support for 32-bit floating-point numbers, 128 kByte local SRAM, and accelerators for MAC (multiply-and-accumulate), exponential/logarithmic operations, and random number generation. The architecture employs adaptive voltage and frequency scaling to reduce power consumption, and it is designed to scale from a single chip to large multi-chip systems via interconnectable 48-chip boards \cite{scholze2026spinnaker2}. SNNs can be implemented on SpiNNaker2 using the open-source software interfaces \texttt{py-spinnaker2} \cite{py-spinnaker2} and \texttt{snn-core} \cite{snn-core}.

A key aspect of the present work was to port our SNL solver NEST implementation onto and reproduce its results on a SpiNNaker2 48-chip board.
The model of our SpiNNaker2 implementation is thus essentially the same as the one for NEST described above. We used SpiNNaker2's \texttt{lif\_curr\_exp} neuron model as a basis, and introduced a scaling factor to account for $C_m$. However, there is one difference with respect to the noise input. Using two Poisson input neurons for each neuron in the recurrent population, as in our NEST implementation, would quickly exceed the SRAM available on SpiNNaker2. 
Therefore, we implemented on SpiNNaker2, by adapting the C-code backend \texttt{snn-core}, a new neuron model featuring an Ornstein-Uhlenbeck (OU) process to approximate Poissonian noise. This approximation is well-established \cite{Ricciardi1977,MorenoBoteParga2010} and holds for high spike rate input and postsynaptic potentials $\frac{\tau_\text{m}}{C_\text{m}} \cdot w_\text{noise}$ that are small compared to the threshold potential $V_\text{th}$.
% The process is described by:
%
% \begin{equation}
% \tau_\textrm{syn}\frac{dI_\textrm{bg}(t)}{dt} = I_0 - I_\textrm{bg}(t) + \sigma_\textrm{wn}\cdot\Gamma(t),\label{eq:OU}
% \end{equation}
%
% where $I_0$ denotes the mean current and $\sigma_\textrm{wn}$ is the standard deviation of the white-noise component. In this expression, $\Gamma(t)$ represents Gaussian white noise with zero mean and variance $1/dt$, which diverges in the limit $dt \to 0$ \cite{gillespie1996exact}. The Ornstein–Uhlenbeck process reproduces the colored-noise power spectrum characteristic of fluctuating synaptic input received by cortical neurons from large presynaptic populations \cite{Destexhe2003}. For this reason, it provides a realistic description of background activity in the model.
To calculate the noise, we made use of the hardware-based random number generation accelerator of the SpiNNaker2 processing elements.

We further extended the neuron model implementation in \texttt{snn-core} by our previously described simulated annealing protocol, thus enabling to execute the full annealing schedule in one hardware run without overhead of multiple setup and retrieval phases.

In general, we adjusted the maximum number of neurons per processing core so that we could accommodate all vertices and edges on the 48-chip board. However, in a few cases it was not possible to accommodate all edges (see the discussion below). 
%to 1 to be able to process large numbers of edges per vertex. \red{For the larger graphs in Gset (G61 up to G72), we had to set the number of neurons per core to 2 to accommodate all vertices on a 48-chip board.}

Before comparing the integrated dynamics of the solver, we validated our SpiNNaker2 implementation against the NEST implementation with respect to the single neuron dynamics, ensuring that there is no significant difference. 
Our code was based on \texttt{py-spinnaker2} commit version 5b9401b and \texttt{snn-core} commit version ccd54d0. We ran our experiments on the JUBIS SpiNNaker2 system at JSC, and further validated with the SpiNNaker2 system hosted by Gesellschaft für wissenschaftliche Datenverarbeitung Göttingen (GWDG).

%% file: sections/Methods/dwave.tex
We used two D-Wave QPUs via JUNIQ at JSC and the Ocean SDK (\texttt{DWaveSampler}, QUBO$\to$BQM): \texttt{Advantage\_system4} (Pegasus) for \emph{ER sparse (exact)} and \emph{ER sparse}, and \texttt{Advantage2\_system2} (JUPSI, Zephyr, 4{,}500--4{,}506 active qubits) for \emph{ER degree}, \emph{WeightedMaxCut (WMC) from the JUNIQ Benchmark Suite (JBS)}~\cite{juniq_wmc,karnad2026jbs}, and \emph{Network Repository} (Table~\ref{tab:dwave_params}).
\begin{table}[t]
\centering
\caption{D-Wave QPU settings (\texttt{DWaveSampler}). Parameters not listed use Ocean SDK defaults.}
\label{tab:dwave_params}
\scriptsize
\setlength{\tabcolsep}{3pt}
\begin{tabular}{@{}lp{6.1cm}@{}}
\toprule
Parameter & Setting \\
\midrule
Reads per instance & 1{,}000 (SDK default: 1) \\
Annealing          & 20\,\textmu s, linear forward (SDK default) \\
Minor embedding    & \texttt{EmbeddingComposite}, 30\,s timeout \\
Chain strength     & \texttt{None} (uniform torque compensation) \\
Other              & \texttt{auto\_scale=True}, no spin-reversal transforms \\
\midrule
\multicolumn{2}{@{}l}{\emph{WMC from JBS} (overrides)} \\
Annealing          & Best of $\{0.5, 20, 100, 1{,}500, 2{,}000\}$\,\textmu s, 1{,}000 reads each \\
Minor embedding    & \texttt{FixedEmbeddingComposite}, seeded \texttt{minorminer} \\
\bottomrule
\end{tabular}
\end{table}

%% file: sections/Methods/workflow.tex
Benchmarking across computing paradigms requires a common interface to heterogeneous platforms at multiple sites. Furthermore, such an interface is needed for the Modular Supercomputing Architecture (MSA) developed at the JSC, which aims to integrate heterogeneous resources under a common infrastructure~\cite{suarez2019msa}.
For the different platforms considered here, building on previous work demonstrating container portability on HPC systems and across sites~\cite{singh2026containers,singh2026unifying}, we implement a lightweight orchestration layer using existing services: PyUNICORE~\cite{benedyczak2016unicore} for HPC job submission, Globus Compute~\cite{chard2020funcx} endpoints on SpiNNaker2 host machines, and the D-Wave REST API for quantum jobs. This provides a common programmatic entry point without requiring additional custom services.

To ensure consistent software environments across independently maintained SpiNNaker2 hosts, we package the QUBO workflow and its dependencies in a single Apptainer image~\cite{kurtzer2017singularity}. The same image can be deployed at different sites without administrative privileges or a background daemon, while retaining host network access for communication with the hardware. To our knowledge, this is the first multi-site deployment of a common Apptainer container environment on SpiNNaker2.% and other systems, supporting consistent software environments across independently maintained sites.

%% file: sections/datasets.tex
%\subsection{Benchmark suite}
\label{sec:suite}
Comparing the SNL solver on NEST/HPC and on SpiNNaker2 with a quantum annealer requires graph instances that span the operating range of all three substrates. Existing MaxCut benchmarks generally cover only part of this range and are mostly designed for one substrate \cite{theilman2022lif,juniq_wmc,karnad2026jbs,yik2025neurobench}.

G-set~\cite{helmberg2000gset} offers only large sparse graphs, all with at least 800 vertices and an edge density of at most 6\,\%. The 16 Network Repository graphs~\cite{rossi2015networkrepository} used in previous spiking-circuit benchmarks~\cite{theilman2022lif} provide real-world network structures, but have at most 725 vertices. Quantum-specific graph sets such as WMC from JBS~\cite{juniq_wmc,karnad2026jbs} and LR-QAOA~\cite{montanezbarrera2025lrqaoa}   contain small and mostly dense instances sized for current QPUs. The WMC from JBS and LR-QAOA instances are complete graphs with at most 102 vertices. None of these collections varies graph size and mean degree independently.

We therefore combine these graph sets with Erd\H{o}s--R\'enyi (ER) graphs generated for this work, which vary graph size and mean degree independently. The resulting benchmark suite contains 2,202 weighted graph instances %in a common QUBO formulation, $E(\mathbf{x}) = \mathbf{x}^\top Q\mathbf{x} = -\mathrm{cut}(\mathbf{x})$
(see Table~\ref{tab:suite}).
In the following, we describe its key characteristics.

% \begin{enumerate}
%     \item  a paired comparison of the same SNL solver in NEST on HPC and on SpiNNaker2, run on every instance;
%     \item a systematic evaluation of the effect of graph size (up to 10,000 vertices, i.e.\ networks of up to 10,000 neurons) and mean degree (up to the complete graph) on solution quality and hardware limits;
%     \item  a comparison with the D-Wave QPU, simulated annealing and a greedy heuristic on common instances, complemented by published results from spiking circuits~\cite{theilman2022lif}, QAOA~\cite{montanezbarrera2025lrqaoa}  and D-Wave's hybrid solver~\cite{vodeb2024maxcut}.
% \end{enumerate}

\subsubsection{Dataset composition}
% \begin{itemize}
% \item

We generate 1,960 Erd\H{o}s--R\'enyi random graph instances $G(n,p)$ with $n$ vertices, in which each pair of vertices is connected with probability
$p$. We set $p=c/(n-1)$, so that the expected mean degree $c$ does not depend on $n$; this allows us to vary the
graph size while keeping the mean degree fixed. Edge weights are taken from $\{0.1,0.2,0.5,1\}$, and graphs with
isolated vertices are discarded. The graphs form three groups:
\emph{ER sparse (exact)}: 900 small graphs with $n=8,10,\dots,24$ and $c\in\{3,6\}$ (50 graphs per combination), small enough
for the exact optimum to be computed by exhaustive enumeration.
\emph{ER sparse}: 280 graphs with $n\in\{32,48,64,96,128,192,256\}$ and $c\in\{6,10\}$ (20 graphs per combination),
which particularly show how graph size affects solution quality at low degree.
\emph{ER degree}: 780 graphs with $n=24$--$256$, mean degrees between 10 and 64 and the complete graph at each size
(20 graphs per combination), which show how connectivity affects solution quality and hardware limits at fixed size.
% \item
We further add 242 graph instances from the literature to compare with existing approaches: 69 G-set graphs~\cite{helmberg2000gset} ($n=800$--$10{,}000$; random, toroidal and planar-union graphs with
unit or $\pm1$ weights and hubs of up to 589 neighbours), the 16 Network Repository
graphs~\cite{rossi2015networkrepository} used by Theilman \emph{et al.}~\cite{theilman2022lif} ($n=39$--$725$, with
clustering and heavy-tailed degree distributions), and 157 complete graphs from WMC from JBS~\cite{juniq_wmc,karnad2026jbs} and
LR-QAOA~\cite{montanezbarrera2025lrqaoa} ($n=5$--$102$, weights from $\{0.1,0.2,0.5,1\}$). G77 and G81
($n=14{,}000$ and $20{,}000$) are not included.

% \end{itemize}

% \subsubsection{Structural coverage}
% 
% The suite spans edge densities  from $2\times10^{-4}$ to 1, and up to 60,999 edges . The ER degree group also populates moderately to highly connected large graphs ($n>130$, $\rho>0.07$), contributing 220 instances compared with one (p-hat700-1) from the external sources.

\subsubsection{Reference solutions}

For each instance, solution quality is evaluated against a reference cut $C^\star$: the exact optimum for the 940 instances with $n\le24$ (900 \emph{ER sparse (exact)}, 20 \emph{WMC from JBS}, and 20 \emph{LR-QAOA}); published best-known cuts for G-set~\cite[Suppl.]{chen2025neurosa}, the Network Repository
graphs~\cite{theilman2022lif}, and LR-QAOA~\cite{montanezbarrera2025lrqaoa}; and otherwise the best cut found by
any solver in this study, including simulated annealing.

\subsubsection{Hardware limits}
Graph structure mandates hardware resource requirements. On SpiNNaker2, local memory (SRAM) determines how many vertices and edges can be stored (as long as according DRAM support of the software stack is pending). On a quantum annealer, vertices whose degree exceeds the number of couplers per qubit require chains of physical qubits, restricting the possible size of the problem.
In our experiments, instances that a platform cannot run are kept in the suite and reported as failures, because they mark the operating limits of the substrate.
% For example, 15 G-set graphs have more vertices than the QPU has working qubits, and the complete graphs with $n\ge192$ are beyond both SpiNNaker2 and the QPU.
\begin{table}[t]
\centering\footnotesize
\setlength{\tabcolsep}{1pt}
\caption{Datasets of the benchmark suite. $\rho$: edge density; $\langle k\rangle$: mean degree; ranges are realised
values. Weights: $\{0.1,0.2,0.5,1\}$ for the Erd\H{o}s--R\'enyi and quantum benchmarks, unit or $\pm1$ for G-set,
unit (14) or continuous weights (2) for the Network Repository.}
\label{tab:suite}
\begin{tabular}{@{}lrrrrr@{}}
\toprule
Source & Inst. & $n$ & $\rho$ & $\langle k\rangle$ & $C^\star$ \\
\midrule
\multicolumn{6}{@{}l}{\emph{Generated}} \\
\quad ER sparse (exact)          & 900     & 8--24        & 0.11--0.96               & 2--8     & exact \\
\quad ER sparse         & 280     & 32--256      & 0.02--0.37               & 5--12    & best found \\
\quad ER degree         & 780     & 24--256      & 0.06--1                  & 9--255   & best found \\
\multicolumn{6}{@{}l}{\emph{External}} \\
\quad WMC from JBS & 98     & 5--102       & 1                        & $n-1$    & exact/best found \\
\quad LR-QAOA    & 59     & 5--100       & 1                        & $n-1$    & exact/published \\
\quad G-set             & 69      & 800--$10^4$  & $2{\times}10^{-4}$--0.06 & 2--48    & published \\
\quad Network Rep.      & 16      & 39--725      & 0.01--0.90               & 3--174   & published/best found \\

\midrule
Total                   & 2{,}202 & 5--$10^4$    & $2{\times}10^{-4}$--1    & 2--255   & \\
\bottomrule
\end{tabular}
\end{table}

% \begin{figure*}[t]
% \centering
% \includegraphics[width=\textwidth]{Figures/dataset_coverage.pdf}
% \caption{Structural coverage of the benchmark suite. (a)~Number of vertices against edge density for each source.
% The dotted line marks $n=24$, the largest size with exact optima. (b)~Structural regimes covered by each source. A
% source covers a regime if at least 5\,\% of its instances, and at least two, fall into it. The three ER columns are
% the three groups of generated graphs.}
% \label{fig:coverage}
% \end{figure*}

%% file: sections/Results/results.tex
\graphicspath{{Figures/Results/}}
% \fitwidth: no-op in IEEE build; LNCS build redefines it to scale wide tables to \textwidth
\providecommand{\fitwidth}[1]{#1}
\label{sec:results-setup}

To showcase our benchmarking framework and investigate, in particular, our SpiNNaker2 implementation, we target the following four research questions:\begin{enumerate}
    \item \textbf{RQ1:} How do the computing substrates compare in solution quality on the same instances?
    \item \textbf{RQ2:} How well does the SNL solver transfer from NEST/HPC simulation to SpiNNaker2?
    \item \textbf{RQ3:} Under which graph conditions does SNL (SpiNNaker2) outperform the QPU?
    \item \textbf{RQ4:} How does SNL (SpiNNaker2) scale to large graphs?
\end{enumerate}

For the best cut $C$ of a solver and the reference cut $C^\star$ we report $\eta = C/C^\star$ in percent and the share
of graphs with $C = C^\star$.
Differences between two solvers on the same graphs are given in percentage points (\%) and tested with a two-sided paired Wilcoxon signed-rank test, excluding ties, with Holm correction.
For the solution quality, simulated annealing (SA; \texttt{dwave-samplers}, 100 reads $\times$ default 1{,}000 sweeps) and a greedy one-exchange heuristic of \texttt{networkx}~\cite{Hagberg2008ExploringNS} serve as classical baselines.

%We refer to ER sparse (exact) and ER sparse together as the ER benchmark, and to ER degree as the degree sweep.
 
% ------------------------------------------------------------------
\subsection*{RQ1: Overall comparison of the computing substrates}
\label{sec:rq1}
 
\begin{figure}[t]
  \centering
  \includegraphics[width=\columnwidth]{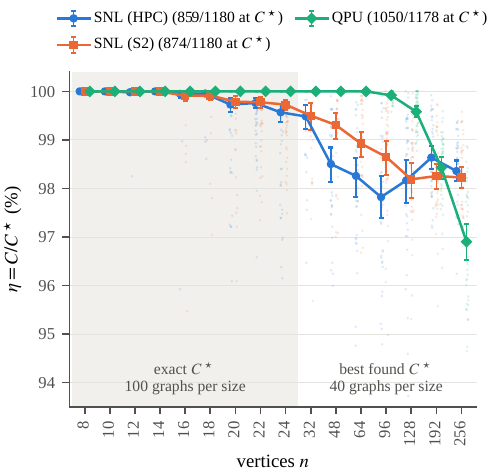}
  \caption{Sparse ER benchmarks: solution quality $\eta = C/C^\star$ against graph size. Dots: single graphs; lines: mean with
    bootstrap 95\,\% confidence interval. Shaded: $n \le 24$, where $C^\star$ is the exact optimum; for larger graphs it
    is the best cut found by any solver. Legend: graphs on which the solver
    reaches $C^\star$.}
  \label{fig:er_quality}
\end{figure}

Table~\ref{tab:quality} gives the overall picture across benchmarks, while Fig.~\ref{fig:er_quality} resolves the ER benchmark by graph
size, and Fig.~\ref{fig:degree} resolves the ER and degree sweep benchmarks by mean degree for different graph sizes.
We found that none of the platforms performs best across all graph types. On ER sparse (exact), where $C^\star$ is the known global optimum, all hardware solvers are near-optimal: the QPU reaches the global optimum on every graph, SA reaches it on all 517 graphs evaluated, and both SNL implementations on 92\,\% of the graphs (mean $\eta \ge 99.88\,\%$).
On ER sparse, the QPU is the most accurate hardware solver up to $n = 128$, is level with the SNL implementations at
$n = 192$, and falls behind at $n = 256$ (Fig.~\ref{fig:er_quality}).
On the dense benchmarks, the order reverses: on ER degree sweep and the complete WMC from JBS graphs, both SNL
implementations stay above 99.4\,\% on average, whereas the QPU reaches 95.9\,\% and 92.7\,\% (Section~\ref{sec:rq3}).
On the real-world Network Repository graphs ($n \leq 725$), both SNL implementations achieve mean solution qualities within 0.5 percentage points of the published cuts. SNL (SpiNNaker2) matches or exceeds the published cut on 7 of the 15 instances for which it returned a result. The QPU achieves a mean solution quality of 97.8\,\% on the 14 graphs it could embed. However, the solvers perform differently across graph types. The QPU exceeds the published cuts on four sparse graphs (ca-netscience, dwt-209, dwt-503 and email-enron-only), where neither SNL implementation does. In contrast, both SNL implementations reach or exceed the published cuts on the three dense graphs (hamming6-2, johnson16-2-4 and ia-infect-hyper), as well as DD687 and inf-USAir97. SNL (NEST/HPC) even yielded a result for p-hat700-1 that exceeds the published cut. All hardware platforms clearly outperform the greedy heuristic. SA achieves the best overall results. %However, the 100\,\% scores on ER sparse and ER degree should be interpreted with care: for these benchmarks, $C^\star$ is defined as the best cut found by any solver, including SA.% Thus, SA reaching $C^\star$ on these graphs (except on ER sparse (exact)) a consequence of how the reference is defined.

% \begin{figure}[t]
%   \centering
%   \includegraphics[width=\columnwidth]{fig2_implementation_gap}
%   \caption{Implementation gap: difference $\eta_\mathrm{S2} - \eta_\mathrm{HPC}$ per graph, coloured by the
%     implementation that found the larger cut. Values below $-4$~pp are drawn at the axis edge and counted. Below each benchmark: graphs on which SNL (SpiNNaker2) / SNL (NEST, HPC)
%     found the larger cut.}
%   \label{fig:impl_gap}
% \end{figure}
 
\begin{table*}[t]
  \centering
  \caption{Mean solution quality $\eta$ (in \%) across graph datasets with valid results. Values in brackets show the percentage of graphs for which the solver reaches $C^\star$. The reference $C^\star$ is the exact optimum (ER sparse (exact)), the best cut found by any solver (ER sparse and ER degree), the exact optimum for $n \leq 24$ and the SA result otherwise (WMC from JBS), or the published cut (Network Repository, G-set, and LR-QAOA). QPU results include only the 549 ER degree graphs that could be embedded. --: No results / not evaluated}.
  \label{tab:quality}
  \footnotesize
  \fitwidth{\input{Tables/table2_quality.tex}}
\end{table*}

% ------------------------------------------------------------------
\subsection*{RQ2: SNL solver on NEST/HPC and on SpiNNaker2}
\label{sec:rq2}

Both SNL implementations, on NEST/HPC and on SpiNNaker2, share the same underlying model but include platform-specific adaptations to hardware and execution constraints (cf. Methods).
In the left-hand side of Table~\ref{tab:paired}, their solution quality is compared on the same graphs.

On ER sparse (exact), the two implementations do not differ significantly
($p_\mathrm{Holm} = 0.719$).
On the other generated benchmarks and the complete graphs, SNL (SpiNNaker2) achieves small but significant gains, by 0.10--0.26\,\% on average ($p_\mathrm{Holm} \le 0.046$).
The gains are concentrated at medium graph sizes ($n \approx 48$--128, see also in Fig. \ref{fig:er_quality}), reaching 0.8\,\% on ER sparse, and show no consistent trend with mean degree.
For $n \geq 192$, the advantage disappears or reverses. On ER sparse graphs at $n = 192$, SNL (SpiNNaker2) trails by 0.38\,\%, although this difference is not significant after Holm correction~($p_\mathrm{Holm} = 0.065$).

On the real-world Network Repository graphs, neither implementation performs significantly better than the other ($p_\mathrm{Holm} = 0.72$): of the 15 graphs both solved, six are tied, SNL (NEST/HPC) finds the larger cut on six and SNL (SpiNNaker2) on three ($-0.25$\,\% on average).
Most differences are below 0.5~{\%}; the two largest occur on small sparse graphs (soc-dolphins, $-2.5$\,\%, and email-enron-only, $-1.2$\,\%), where SNL (NEST/HPC) reaches the published cut and SNL (SpiNNaker2) does not. On the dense graphs (hamming6-2, johnson16-2-4, ia-infect-hyper) both reach or exceed the published cut, and
SNL (SpiNNaker2) exceeds it on ia-infect-dublin, where SNL (NEST/HPC) does not.
p-hat700-1 could only be solved on NEST/HPC as the high number of edges could not be mapped onto SpiNNaker2 (see discussion).

The two implementations exhibit more divergence on G-set.
SNL (NEST/HPC) finds the larger cut on 50 of the 63 graphs, with a mean difference (S2 $-$ HPC) of $-3.07$\,\%
($p < 10^{-5}$).
This gap is driven largely by 14 SpiNNaker2 runs in which the best sample occurred early in the anneal
($\beta \le 3.75$) and did not improve at higher $\beta$; on these graphs $\eta$ ranges from 56.6 to 97.1\,\%
(median 85\,\%).
On the remaining 49 graphs the mean difference is $-0.6$\,\%.
% \begin{figure}[t]
%   \centering
%   \includegraphics[width=\columnwidth]{fig2_implementation_gap}
%   \caption{Implementation gap: difference $\eta_\mathrm{S2} - \eta_\mathrm{HPC}$ per graph, coloured by the
%     implementation that found the larger cut. Values below $-4$~pp are drawn at the axis edge and counted. Below each benchmark: graphs on which SNL (SpiNNaker2) / SNL (NEST, HPC)
%     found the larger cut.}
%   \label{fig:impl_gap}
% \end{figure}
 
\begin{table}[t]
  \centering
  \caption{Paired comparisons on the graphs on which both solvers returned a result. S2: SNL (SpiNNaker2); HPC: SNL
    (NEST/HPC). $\Delta\eta$: mean difference in \%; better: graphs on which the first / second solver found the
    larger cut; $p$: two-sided Wilcoxon signed-rank test, excluding ties, Holm-corrected. --: QPU not evaluated.}
  \label{tab:paired}
  \footnotesize
  \setlength{\tabcolsep}{3pt}
  \input{Tables/table3_paired.tex}
\end{table}

% ------------------------------------------------------------------
\subsection*{RQ3: Graph structure and SpiNNaker2 vs. QPU}
\label{sec:rq3}

\begin{figure*}[t]
  \centering
  \includegraphics[width=\textwidth]{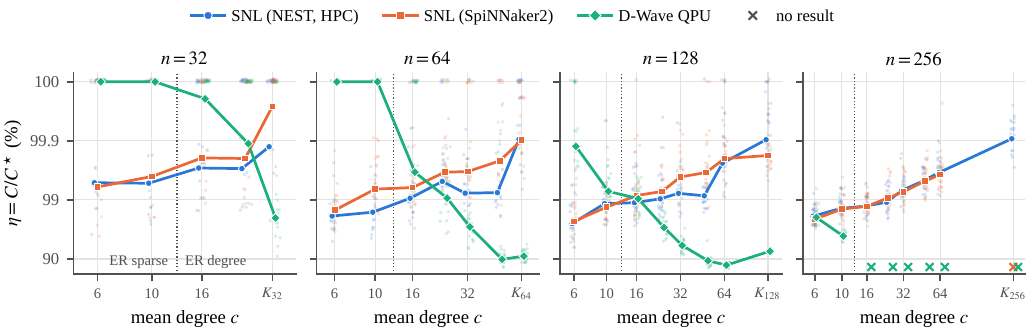}
  \caption{Effect of mean degree at fixed graph size: $\eta$ against mean degree $c$; the last point of each panel is
    the complete graph $K_n$. Within each panel, left of the dotted line: ER sparse benchmark; right: ER degree benchmark. Lines: mean; dots: single graphs. The $y$ axis is logarithmic in the gap
    $100 - \eta$. Crosses: no result for any graph (QPU: no embedding found; SNL (SpiNNaker2): run failed).}
  \label{fig:degree}
\end{figure*}

\begin{figure}[t]
  \centering
  \includegraphics[width=\columnwidth]{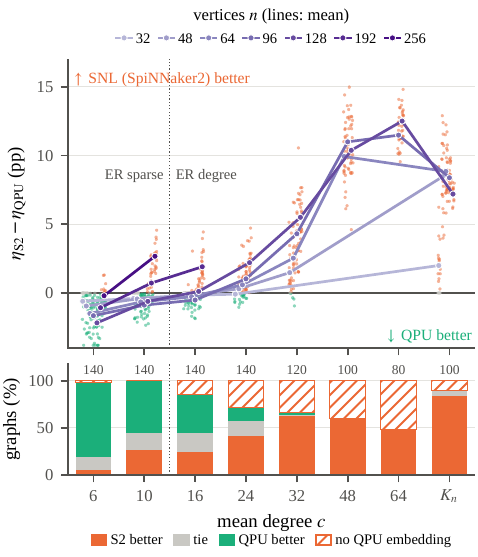}
  \caption{Gap between SNL (SpiNNaker2) and the QPU against mean degree: paired difference
    $\eta_\mathrm{S2} - \eta_\mathrm{QPU}$, mean per graph size with bootstrap 95\,\% confidence interval; above zero,
    SNL (SpiNNaker2) found the larger cut. Left of the dotted line: ER sparse benchmark; right: ER degree benchmark;
    $K_n$: complete graph. Crosses: the QPU found no embedding for any graph.}
  \label{fig:gap_degree}
\end{figure}

Across our benchmark suite, the relative performance of SNL (SpiNNaker2) and the
D-Wave QPU depends strongly on graph structure (Figs.~\ref{fig:degree}
and~\ref{fig:gap_degree}).

On sparse graphs ($c \leq 10$), the QPU generally finds near-optimal solutions and
outperforms SNL (SpiNNaker2): it finds larger cuts on 69 and 189 graphs in the
ER sparse (exact) and ER sparse benchmarks, respectively, against 0 and 45 for
SNL (SpiNNaker2) (Table~\ref{tab:paired}). This advantage decreases with graph
size and reverses at $n=256$, where SNL (SpiNNaker2) finds larger cuts on all 20
graphs with $c=10$.

For denser graphs, SNL (SpiNNaker2) achieves higher solution quality. This change
in relative performance occurs between $c=16$ and $c=24$, at lower mean degrees
for larger graphs. At $c \geq 48$, the QPU's solution quality drops to about
90\,\%, whereas both SNL implementations remain above 99\,\%
(Fig.~\ref{fig:degree}). SNL (SpiNNaker2) leads by 1.5--5.5\,{\%} at $c=32$ and
9.9--12.5\,{\%} at $c=48$ and $64$, and by up to 8.8\,{\%} on complete graphs. Across
the ER degree dataset, it finds larger cuts on 350 graphs, compared with 87 for the
QPU (+3.80\,{\%}); on complete WMC from JBS graphs, the corresponding counts are 70 and 3
(+7.22\,{\%}). These comparisons cover only graphs the QPU could embed; for a
further 231 dense graphs it found no embedding, and SNL (SpiNNaker2) solved 191
of them.

% Across our benchmarks suite, the relative performance of SNL (SpiNNaker2) and the D-Wave QPU depends strongly on the mean degree of the graph  (Figs.~\ref{fig:degree} and~\ref{fig:gap_degree}).

% On sparse graphs ($c \le 10$), the QPU generally finds near-optimal solutions and
% outperforms SNL (SpiNNaker2). It finds larger cuts on 69 and 189 graphs in the ER exact and ER sparse benchmarks, respectively (Table~\ref{tab:paired}).  This advantage decreases with graph size and reverses at $n=256$, where SNL (SpiNNaker2) finds the larger cut on all 20 graphs with $c=10$.

% For denser graphs, SNL (SpiNNaker2) achieves higher solution quality than the QPU. This change in relative performance occurs between $c=16$ and $c=24$, at lower mean degrees for larger graphs (Fig.~\ref{fig:gap_degree}). 

% With increasing mean degree, the QPU's solution quality falls to about 90\,\% at
% $c \geq 48$, whereas both SNL implementations remain above 99\,\%
% (Fig.~\ref{fig:degree}).
% 
% The relative performance reverses between $c=16$ and
% $c=24$, at lower mean degrees for larger graphs (Fig.~\ref{fig:gap_degree}).
% SNL (SpiNNaker2) leads by 1.5--5.5\,pp at $c=32$ and by 9.9--12.5\,pp at $c=48$
% and $64$, with a lead of up to 8.8\,pp on complete graphs. Across the ER degree
% sweep, it finds larger cuts on 350 graphs, compared with 87 for the QPU
% (+3.80\,pp); on the complete JUNIQ graphs, the corresponding counts are 70 and 3
% (+7.22\,pp).

% \begin{figure}[t]
%   \centering
%   \includegraphics[width=\columnwidth]{fig5_switching_edges}
%   \caption{SNL (SpiNNaker2) against the QPU by number of edges $m$, for every graph run on both (ER benchmark,
%     degree sweep, JUNIQ, Network Repository). (a) Difference
%     $\eta_\mathrm{S2} - \eta_\mathrm{QPU}$ per graph; line: median per bin. (b) Outcome per bin, with the number of
%     graphs above; hatched: the QPU found no embedding. Dotted: equal odds from a logistic fit on the pooled graphs
%     ($m \approx 716$).}
%   \label{fig:switching}
% \end{figure}

% ------------------------------------------------------------------
\subsection*{RQ4: SNL (SpiNNaker2) on large graphs}
\label{sec:rq4}
On G-set, SNL (SpiNNaker2) returned valid results for 65 of 69 graphs, including graphs with up to 10,000 vertices and 41,459 edges (G63), using the same settings as for the smaller benchmarks.
Its median $\eta$ was 97.6\,\% for unit-weight graphs and 93.4\,\% for graphs with $\pm1$ weights (SNL (NEST/HPC): 98.4\,\% and 93.5\,\%, respectively).
Solution quality decreased only slightly with size: for unit-weight graphs, the median was 98.2\,\% for $n \leq 1{,}000$ and 97.3\,\% for $n = 5{,}000$--10,000.
SNL (SpiNNaker2) found a larger cut than greedy on 54 of the 65 graphs. On the real-world Network Repository graphs ($n \leq 725$), it matched or exceeded the published cut \cite{theilman2022lif} on 7 of 15 instances.

Four G-set runs (G1--G4) returned no valid sample on SpiNNaker2. 
These failures cannot be explained by graph size alone: G5--G10 have the same size and degree as G1--G4 but ran successfully. SNL (SpiNNaker2) also solved G63 with 41,459 edges and G-set graphs with hubs of several hundred neighbours. Thus, neither the number of edges nor the maximum degree alone can explain these failures. 

%% file: Tables/table2_quality.tex
\begin{tabular}{@{}lrrrrrrl@{}}
\toprule
Benchmark & Graphs & SNL (HPC) & SNL (S2) & QPU & SA & Greedy & No result \\
\midrule
ER sparse (exact) & 900 & 99.88 (92) & 99.90 (92) & 100.00 (100) & 100.00 (100) & 97.57 (44) & SA 383 \\
ER sparse & 280 & 98.46 (11) & 98.72 (15) & 99.28 (54) & 100.00 (100) & 95.80 (4) & QPU 2 \\
ER degree & 780 & 99.45 (20) & 99.58 (25) & 95.86 (28) & 100.00 (100) & 97.77 (4) & SNL (S2) 40, QPU 231 \\
Complete (WMC from JBS) & 98 & 99.78 (40) & 99.88 (55) & 92.66 (28) & 100.00 (100) & 98.77 (21) & -- \\
Complete (LR-QAOA) & 59 & 99.69 (56) & 99.87 (66) & -- & 100.00 (100) & 98.04 (15) & -- \\
G-set & 69 & 96.34 (0) & 93.15 (0) & -- & 98.94 (13) & 87.60 (0) & SNL (S2) 6 \\
Network Repository & 16 & 99.80 (56) & 99.50 (47) & 97.82 (43) & 100.39 (94) & 97.49 (25) & SNL (S2) 1, QPU 2 \\
\bottomrule
\end{tabular}

%% file: Tables/table3_paired.tex
\begin{tabular}{@{}lrrrrrr@{}}
\toprule
& \multicolumn{3}{c}{S2 $-$ HPC} & \multicolumn{3}{c}{S2 $-$ QPU} \\
\cmidrule(lr){2-4}\cmidrule(l){5-7}
Benchmark & $\Delta\eta$ & better & $p$ & $\Delta\eta$ & better & $p$ \\
\midrule
ER sparse (exact) & +0.02 & 53/53 & 0.719 & -0.10 & 0/69 & $<10^{-11}$ \\
ER sparse & +0.26 & 137/120 & 0.046 & -0.56 & 45/189 & $<10^{-11}$ \\
ER degree & +0.16 & 364/244 & $<10^{-9}$ & +3.80 & 350/87 & $<10^{-54}$ \\
WMC from JBS & +0.10 & 38/20 & 0.012 & +7.22 & 70/3 & $<10^{-12}$ \\
LR-QAOA & +0.18 & 22/9 & 0.032 & -- & -- & -- \\
G-set & -3.07 & 13/50 & $<10^{-5}$ & -- & -- & -- \\
Netw.\ Rep. & -0.25 & 3/6 & 0.719 & +1.65 & 6/5 & 0.465 \\
\bottomrule
\end{tabular}

%% file: sections/discussion/discussion.tex
%We discuss in the following the capabilities and limitations of our benchmarking framework as well as the results that we obtained with it, with a particular focus on the implementation of the SNL solver on SpiNNaker2.

% ---------------------------------------
\subsection*{Solver performance depends on graph structure}

Each of the hardware systems considered here has its advantages and drawbacks when solving QUBO problems.
HPC systems typically face limitations of memory bandwidth and exhibit a large overhead for their synchronous communication architecture.
Through its massively parallel architecture with asynchronous communication, neuromorphic event-based systems like SpiNNaker2 enable local computation that may overcome these issues.
However, SpiNNaker2 is subject to restrictions in numerical precision and programming flexibility, and further development is needed for it to become fully production-ready.
Quantum computing systems such as D-Wave Advantage and Advantage2, on the other hand, promise tremendous speed-ups, while also being subject to ongoing development where scalability remains a key issue.
To assess these trade-offs, including scalability, we used datasets comprising graphs across a wide range of vertex and edge numbers.
%including the established Gset dataset.
The results that we obtained with our benchmarking framework show that the solver performance strongly depends on these graph structure parameters, and no single platform performs best
across all instances.

The QPU performs best on sparse graphs, but its performance and embeddability deteriorate as graph density increases due to minor-embedding overhead: high-degree vertices require longer chains of physical qubits that break more often and demand substantially more physical qubits than logical variables. In our experiments, \texttt{Advantage\_system4} solved sparse ER graphs up to 256 nodes (missing 2 of 40 instances at $n=256$), whereas \texttt{Advantage2\_system2} solved \emph{ER degree} graphs up to 192 nodes (at $c=16$, failing on all 120 instances at $n=256$) and \emph{Network Repository} graphs up to 503 nodes (failing at $n\ge 700$). Thus, QPU scalability depends not only on variable count, but also on connectivity, hardware topology, and embedding availability.
SNN-based solvers such as SNL (on NEST/HPC and SpiNNaker2) avoid this overhead: here, each vertex is a single neuron and each edge a
symmetric pair of synapses, irrespective of the degree.
This makes the representation more suitable for dense graphs. However, although the spike routing on SpiNNaker2 is by default optimized for dense networks by reducing the memory per synapse (cf.~\cite{vonSeeler2026road}), the growing number of synaptic connections
still hits hardware constraints.

% ---------------------------------------
\subsection*{Portability of the SNL solver across platforms}

We found that SNL transfers from NEST on HPC to SpiNNaker2 without a substantial loss in solution
quality, and on several benchmarks the SpiNNaker2 implementation even performs slightly better.
This suggests that simple stochastic LIF dynamics can provide useful solutions across different computing platforms, despite
differences in their implementation.
However, the failures on some large, dense graphs show that the current SpiNNaker2 implementation does not yet scale
reliably to every graph structure; we attribute them to the limited on-chip memory of the processing elements.
Moreover, multi-board simulations, which would be needed for larger graphs, lacked software support at the time of this study.

There is a large variety of possible solvers that may be implemented on the HPC and SpiNNaker hardware systems that we considered.
With the SNL solver, we showcased one particular, simple example, following Occam's razor.
Parameter tuning has not been performed for this solver; we therefore expect that significant performance improvements are possible for other neural-sampling-based solvers on HPC/NEST and SpiNNaker2.
% Discuss how our SNL model is distinct from the LIF models in \cite{theilman2022lif}?

% ---------------------------------------
\subsection*{Current scope and outlook}

We focused here on solution quality, whereas runtime and energy efficiency are also critical for selecting hardware---for instance, comparing time-to-solution at 90\,\% solution quality within our framework to reveal cross-platform trade-offs. Energy measurements, however, remain more challenging due to differing host systems and cooling architectures.

Regarding scalability on SpiNNaker2, future support of the additional, much larger DRAM of each SpiNNaker2 chip may circumvent the memory restrictions for dense graphs, although this will likely increase the runtime.
For larger but sparse graphs, multi-board simulations will be critical.
While quantum computing faces strong limitations in scalability, it may provide further benefits through hybrid approaches~(cf.~\cite{vodeb2024maxcut}).
Beyond this, by considering mixed-signal neuromorphic systems such as BrainScaleS-2 \cite{pehle2022brainscales} within our framework, we would expect that tremendous benefits for runtime, and possibly also energy efficiency, can be revealed.

Finally, similar to previous studies, we considered only MaxCut as one important example of a QUBO problem.
However, many other combinatorial optimization problems can be formulated as QUBO problems \cite{glover2019quantum}.
Therefore, within the comparative framework presented here, hardware-specific QUBO solvers may further be evaluated on problems such as Maximum Independent Set, Maximum 2-Sat, Map Coloring, Traveling Salesman, and others.

% ---------------------------------------
\subsection*{Conclusion}

Taken together, our findings highlight the importance of evaluating QUBO solvers on diverse graph structures.
Results on small or sparse graphs alone could not have revealed the limitations of either the quantum or the
neuromorphic approach.
The benchmark suite presented here provides a common basis for such comparisons, with exact references, controlled density
variations, and large and real-world instances.
Together with the SNL solver as a simple, portable neuromorphic baseline, it offers a reproducible reference point for future
neuromorphic, quantum, and classical solvers.